\documentclass[conference]{IEEEtran}
\IEEEoverridecommandlockouts

\usepackage[T1]{fontenc}
\usepackage[utf8]{inputenc}
\usepackage{amsmath,amssymb,amsfonts}
\usepackage{newtxtext,newtxmath}
\usepackage{graphicx}
\usepackage[table,dvipsnames]{xcolor}
\usepackage{textcomp}
\usepackage{booktabs}
\usepackage{multirow}
\usepackage{tabularx}
\usepackage{array}
\usepackage{microtype}
\usepackage{float}
\usepackage{balance}
\usepackage[hidelinks]{hyperref}
\usepackage{tikz}
\usepackage{pgfplots}
\pgfplotsset{compat=1.18}
\usetikzlibrary{arrows.meta,positioning,shapes.geometric,fit,calc,backgrounds,
                decorations.pathreplacing,patterns}
\usepackage[most]{tcolorbox}

\definecolor{inkA}{HTML}{1F3B63}   % deep navy   -- primary
\definecolor{inkB}{HTML}{2E7D6B}   % teal        -- secondary
\definecolor{inkC}{HTML}{B4651B}   % amber       -- tertiary
\definecolor{inkD}{HTML}{5E4B8B}   % plum        -- quaternary
\definecolor{inkE}{HTML}{A32E2E}   % brick       -- negative
\definecolor{inkG}{HTML}{5A6472}   % slate       -- neutral

\hypersetup{colorlinks=true,linkcolor=inkA,citecolor=inkA,urlcolor=inkA}

\newtcolorbox{keyfinding}[1][]{%
  enhanced, breakable=false, boxrule=0.5pt, arc=2pt,
  colback=inkA!4, colframe=inkA!65,
  left=5pt, right=5pt, top=3pt, bottom=3pt,
  fonttitle=\bfseries\footnotesize\sffamily, coltitle=white,
  colbacktitle=inkA!85, attach boxed title to top left={xshift=5pt,yshift=-2pt},
  boxed title style={boxrule=0pt,arc=1pt,left=3pt,right=3pt,top=1pt,bottom=1pt},
  fontupper=\footnotesize, #1}

\newtcolorbox{contribbox}[1][]{%
  enhanced, breakable=false, boxrule=0.5pt, arc=2pt,
  colback=inkB!5, colframe=inkB!60,
  left=5pt, right=5pt, top=4pt, bottom=4pt,
  fontupper=\footnotesize, #1}

\newcommand{\rih}[1]{\par\smallskip\noindent\textbf{#1.}\enspace\ignorespaces}
\newcommand{\system}{SCRIBE}
\newcommand{\source}[1]{\textsf{\footnotesize #1}}
\newcommand{\ims}{IMS}

\newcommand{\aut}[4]{%
  \makebox[0.25\textwidth][c]{%
    \begin{tabular}[t]{@{}c@{}}
      {\fontsize{11}{13.2}\selectfont #1}\\[1pt]
      {\fontsize{10}{12}\selectfont \textit{#2}}\\
      {\fontsize{10}{12}\selectfont #3}\\
      {\fontsize{10}{12}\selectfont #4}
    \end{tabular}}}

\begin{document}

\title{SCRIBE: A Source-Cumulative Retrospective\\
Incident-Briefing Engine for\\
Automated Postmortem Generation}

\author{%
\aut{Shawn Pan}{Microsoft}{Cambridge, USA}{shawnpan@microsoft.com}%
\aut{PavanUttej Ravva}{Microsoft}{Redmond, USA}{pravva@microsoft.com}%
\aut{Walt Williams}{Microsoft}{Sunnyvale, USA}{walwilliams@microsoft.com}%
\aut{CJ Barberan}{Microsoft}{Cambridge, USA}{cjbarberan@microsoft.com}\\[10pt]
\aut{Nutan Sahoo}{Microsoft}{Cambridge, USA}{nutansahoo@microsoft.com}%
\aut{Ziran Min}{Microsoft}{Cambridge, USA}{ziranmin@microsoft.com}%
\aut{David Gross}{Microsoft}{Redmond, USA}{davidgross@microsoft.com}%
\aut{Irene Shaffer}{Microsoft}{Cambridge, USA}{irene.shaffer@microsoft.com}%
\thanks{All authors are with the Microsoft AI Development Acceleration Program
(MAIDAP).}%
\thanks{Product, service, and internal-system identifiers are generalized
throughout this manuscript. No verbatim transcript, chat, email, or
postmortem content appears anywhere in the paper, and all reported figures are
aggregates released under the controls described in
Section~\ref{sec:privacy}.}%
}

\maketitle

%=============================================================================
\begin{abstract}
Incident postmortems are the institutional memory of large-scale cloud
operations, yet authoring them remains manual, slow, and inconsistent. We
present \system{}, an agent-orchestrated pipeline that generates structured
postmortems
from heterogeneous incident evidence. Rather than an exhaustive combinatorial
sweep over data sources, we run a \emph{cumulative source-addition study}:
starting from a realistic single-source baseline and incrementally layering
higher-signal evidence, then adding orchestration. Beginning from an
automatically generated incident summary (quality 3.0/5), adding incident-bridge
transcript and bridge chat raises quality to 4.2/5---a ${\sim}40\%$ relative
gain and the single largest contributor of any source---after which workplace
collaboration signals, section-wise generation, and human-in-the-loop (HITL)
pool correction lift the system to 4.6/5. Unlocking compliant access to
bridge-call evidence, a barrier that had independently blocked seven or more
engineering organizations, is the key enabler. HITL \emph{pool} correction
produces the largest single recall improvement (+9.9 points, to 49.3\%) because
corrections are written back to the shared evidence pool rather than to the
generated prose, so a single fix compounds across every downstream section.
\system{} outperforms its own prior version (4.2/5), a general-purpose LLM
assistant baseline (3.5/5), and a production incident-management agent (3.0/5).
Two on-call engineers rated satisfaction 95/100, judged drafts ``90--95\% of the
way there,'' and unanimously would deploy the system, cutting authoring time
from hours to minutes. We evaluate throughout with three complementary
metrics---LLM-as-a-Judge quality, atomic-fact precision, and QA-based
recall---so that agreement between metrics yields confidence no single metric
provides. Finally, because incident evidence is saturated with personal and
commercially sensitive content, we describe the access, handling, and
disclosure practices under which the system operates and under which every
figure in this paper is reported.
\end{abstract}


%=============================================================================
\section{Introduction}
\label{sec:introduction}

Large-scale cloud platforms fail continuously and in small ways. Most of these
failures are absorbed by redundancy and automation, but a steady minority
escalate into customer-visible incidents that must be detected, diagnosed,
mitigated, and then---critically---\emph{explained}. The explanation is the
postmortem: a structured retrospective that records what broke, who it affected,
how it was found, what the timeline was, why it happened, how it was mitigated,
what will prevent recurrence, what was learned, and which follow-up work items
were opened. Empirical studies of production incident handling in cloud services
have repeatedly shown that this retrospective step is where systemic reliability
improvement actually originates: the majority of mitigations are operational
rather than code-level, and the organizational learning that prevents the
\emph{next} incident is encoded in the postmortem rather than in the fix
itself~\cite{ghosh2022fight,notaro2021aiops}.

Despite that importance, the postmortem is the step teams most reliably
under-invest in. It arrives after the adrenaline has drained, after the on-call
engineer (OCE) has been awake for eleven hours, and after the incident's
participants have dispersed back to their own backlogs. The author must
reconstruct a coherent narrative from evidence scattered across an incident
management system (\ims{}), the live incident \emph{bridge call} where diagnosis
actually happened, in-call chat, team channels, and email escalations. In
practice this reconstruction consumes hours per incident and still routinely
produces documents that are incomplete, internally inconsistent, or vague
precisely where they should be specific---the action items.

\subsection{Why This Is Hard}

Three structural properties of incident evidence make automation nontrivial.

\textbf{Heterogeneity.} The evidence spans four qualitatively different
registers: structured metadata (severity, ownership, timestamps), machine-%
generated summaries, semi-structured operational chatter (commands, dashboard
links, query results pasted into chat), and free-flowing human speech. These
registers disagree about granularity, about vocabulary, and---frequently---about
facts. A timestamp in structured metadata and a timestamp asserted verbally on
a bridge call are both ``true'' in different senses, and a naive concatenation
produces a document that contradicts itself.

\textbf{Signal asymmetry.} The sources are not interchangeable. The single
richest source of \emph{resolution} knowledge is the bridge call, because that
is where hypotheses are proposed, discarded, and finally confirmed. Structured
metadata, by contrast, records the outcome of that process but almost none of
its reasoning. An agent grounded only on metadata and machine summaries is
therefore structurally incapable of explaining \emph{why} an incident was
mitigated the way it was, no matter how capable the underlying model is.

\textbf{Access and volatility.} Bridge evidence is also the hardest to obtain.
It sits behind security, privacy, and compliance boundaries that exist for
excellent reasons, and it is ephemeral: the chat and transcript APIs backing
bridge calls in our environment purge content after roughly three to four weeks.
Many incidents are not postmortemed inside that window. An agent that reads
bridge data lazily, on demand, will therefore degrade silently to the weakest
sources for exactly the incidents that most warrant a careful retrospective.
Before this project, seven or more independent engineering organizations within
a single large provider had separately attempted, and failed, to obtain
programmatic access to this data.

\subsection{Our Approach}

\system{} is an agent-orchestrated pipeline that attacks all three problems at
once. It collects and \emph{persists} eight incident sources into a reconciled
evidence pool; it generates the postmortem one section at a time from that pool;
and it exposes a human-in-the-loop review step whose corrections are written
back into the \emph{pool} rather than into the generated prose.

Our central empirical contribution is methodological. Rather than a
combinatorial sweep over the $2^{8}$ possible source subsets---expensive,
uninterpretable, and unfaithful to how such a system is actually built---we run
a \textbf{cumulative source-addition study}. We begin from the most realistic
weak baseline available to any team today (the \ims{}'s own automatically
generated incident summary) and add one higher-signal input at a time,
measuring the marginal contribution of each. Once the evidence pool is complete,
we layer two orchestration techniques---section-wise generation and HITL pool
correction---and measure their additional lift on top of a fixed evidence set.
This design mirrors the actual build order of the system, isolates
\emph{bridge data} as the dominant driver of quality, and yields an explicit
cost--benefit ordering that another team can use to decide which evidence is
worth the engineering and compliance investment of acquiring.

We organize the study around four research questions:

\begin{contribbox}
\textbf{RQ1.} What is the \emph{marginal} contribution of each incident data
source to generated-postmortem quality, and which source dominates?\\[2pt]
\textbf{RQ2.} Holding evidence fixed, does section-wise generation outperform
single-pass generation?\\[2pt]
\textbf{RQ3.} Does applying human corrections to the shared evidence
\emph{pool}, rather than to the generated text, produce compounding gains?\\[2pt]
\textbf{RQ4.} Do three independent metric families---judge-based quality,
atomic-fact precision, and QA-based recall---agree closely enough that their
consensus can substitute for the human evaluation we cannot run at scale?
\end{contribbox}

\subsection{Findings and Contributions}

The answers are, briefly: bridge data dominates by a wide margin; section-wise
generation is a free win; pool correction compounds; and the three metrics are
in productive tension that makes their agreement informative. Concretely,
(i)~bridge transcript and bridge chat together raise quality from 3.0/5 to
4.2/5---a ${\sim}40\%$ relative improvement and the largest single contribution
of any addition we measured; (ii)~section-wise generation improves quality by
$+0.33$ (4.38/5 $\rightarrow$ 4.71/5) with no new data at all; and (iii)~HITL
pool correction delivers the largest single recall gain in the study
($+9.9$ points, to 49.3\%) \emph{while simultaneously raising} precision to
96.6\%, a combination that text-level editing cannot produce. The full system
reaches 4.6/5, ahead of its prior version, a general-purpose LLM assistant
baseline, and a production \ims{}-native agent.

This paper contributes:

\begin{itemize}
  \item A \textbf{cumulative source-addition methodology} for multi-source
        generation systems that quantifies the marginal value of each evidence
        source and, in our setting, establishes bridge-call data as the
        dominant quality driver.
  \item An \textbf{eager data-collection mechanism} that persists bridge
        evidence past the 3--4 week retention window of the underlying APIs,
        converting bridge grounding from best-effort into a reliable
        precondition of the pipeline.
  \item A \textbf{section-wise generation pipeline with HITL pool correction},
        in which feedback is applied to the evidence rather than to the prose
        so that a single correction compounds across all downstream sections
        and survives regeneration.
  \item A \textbf{three-metric evaluation framework} (LLM-as-a-Judge quality,
        atomic-fact precision, QA-based recall) together with an analysis of
        when the metrics diverge and why that divergence is diagnostic rather
        than contradictory.
  \item A \textbf{data-handling and disclosure account} for operating
        generative agents over incident and workplace communication data:
        scope-limited retrieval under existing access control, inference-only
        model use, human review before publication, and aggregate-only
        reporting.
\end{itemize}

The remainder of the paper is organized as follows.
Section~\ref{sec:background} defines the postmortem artifact and the workflow it
sits in. Section~\ref{sec:related} surveys related work across seven areas.
Section~\ref{sec:method} describes \system{}.
Section~\ref{sec:privacy} details the privacy and governance protocol.
Section~\ref{sec:evaluation} presents the evaluation framework,
Section~\ref{sec:results} the results, and Sections~\ref{sec:discussion}
and~\ref{sec:threats} the discussion and threats to validity.

%=============================================================================
\section{Background and Problem Setting}
\label{sec:background}

\subsection{The Postmortem Artifact}

A postmortem in our setting is a structured document with eight canonical
sections. \emph{Impact} states severity, affected customers or tenants, and
blast radius. \emph{Detection} states how and when the incident became known,
distinguishing monitor-driven detection from customer-reported discovery.
\emph{Timeline} is the chronological spine---trigger, detection, engagement,
mitigation, resolution---and is the section reviewers scrutinize most closely.
\emph{Root Cause} identifies the technical cause and contributing factors.
\emph{Mitigation} records the steps actually executed to restore service.
\emph{Prevention} proposes systemic changes. \emph{Lessons Learned} captures
organizational and technical takeaways. \emph{Action Items} enumerates specific,
owned follow-ups.

These sections have very different evidentiary needs. Impact and Detection are
well served by structured metadata. Timeline requires reconciling timestamps
across sources that disagree. Root Cause and Mitigation depend almost entirely
on the reasoning that occurred live, on the bridge. Action Items require
distinguishing commitments that were actually made from suggestions that were
floated and dropped---a distinction that is present in conversation and absent
from every structured source. This heterogeneity of need is the direct
motivation for section-wise generation (Section~\ref{sec:sectionwise}).

\subsection{The Authoring Workflow}

The postmortem author is typically the OCE who owned mitigation, writing between
one and several days after resolution. They open the \ims{} record for metadata
and the machine-generated summary; they scroll the bridge chat for pasted
queries and links; they replay or skim the bridge recording if one exists and if
it has not yet expired; they search team channels for the escalation thread; and
they search email for the customer-communication trail. They then write. The
task is not intellectually difficult so much as it is an exercise in evidence
archaeology under fatigue, and it is exactly the shape of task where an agent
with reliable access to all the evidence at once has a structural advantage over
a human with sequential access to some of it.

\subsection{Design Constraints}

Three constraints shaped the system. First, \textbf{trust before coverage}: a
postmortem that invents a plausible-sounding root cause is worse than no
postmortem, because it enters the organizational record and is cited later.
This biases every design decision toward grounding and toward conservative
action-item generation. Second, \textbf{the human stays in the loop}: the OCE
is the accountable author, so the system is a drafting assistant with an
explicit review surface, not an autonomous publisher. Third,
\textbf{compliance is a first-class requirement, not a postscript}: the evidence
contains personal data, customer identifiers, and commercially sensitive
operational detail, so access scoping and disclosure limits are part of the
design rather
than deployment caveats (Section~\ref{sec:privacy}).

%=============================================================================
\section{Related Work}
\label{sec:related}

\subsection{Empirical Studies of Cloud Incident Management}

A body of empirical work characterizes how large cloud services actually handle
incidents. Ghosh et al.~\cite{ghosh2022fight} analyze high-severity postmortems
from a year of a large production service and find that the overwhelming
majority of mitigations are operational---rollbacks, configuration changes,
capacity moves---rather than code fixes, and they quantify where the time
actually goes across detection, diagnosis, and mitigation. Related work
characterizes incident prioritization, triage, and the identification of linked
incidents whose root causes co-occur~\cite{chen2020linked}. Notaro et
al.~\cite{notaro2021aiops} survey the broader AIOps failure-management
landscape. This literature establishes both the cost of incident handling and
the central role of the retrospective record, but it treats the postmortem as a
\emph{data source} to be mined rather than as an artifact to be generated. Our
work inverts that relationship.

\subsection{LLMs for Root-Cause Analysis and Mitigation}

The most active adjacent thread applies large language models to root-cause
identification and mitigation recommendation. Ahmed et
al.~\cite{ahmed2023recommending} fine-tune LLMs to propose root causes and
mitigation steps from incident metadata, establishing that generative models can
produce operationally useful hypotheses. Chen et al.~\cite{chen2024rcacopilot}
build a production root-cause-analysis copilot that retrieves historically
similar incidents and reasons over their handling. Zhang et
al.~\cite{zhang2024incontext} show that in-context learning with a frontier
model can match or exceed fine-tuned pipelines for automated root causing,
substantially reducing the operational burden of keeping a model current. Roy
and colleagues, and subsequent agentic work, extend this to tool-augmented
agents that actively query telemetry during diagnosis.

Jin et al.~\cite{jin2023assess} are closest in spirit to us: they use LLMs to
assess and summarize outages, producing condensed narratives of what happened.
\system{} differs along three axes. First, \emph{scope}: we generate the full
eight-section postmortem lifecycle---impact, detection, timeline, root cause,
mitigation, prevention, lessons, and owned action items---rather than a
narrative summary. Second, \emph{grounding}: our evidence pool includes bridge
transcript and bridge chat, which prior systems could not access, and we show
quantitatively that this is where most of the achievable quality lives. Third,
\emph{orchestration}: we treat the human correction step as a mechanism that
modifies the evidence, not the output.

\subsection{Troubleshooting Knowledge and Runbook Automation}

A parallel line of work targets the \emph{prospective} counterpart of the
postmortem: recommending the right troubleshooting guide during an incident.
Jiang et al.~\cite{jiang2020mitigate} establish empirically that engineers spend
a substantial fraction of mitigation time simply locating the right guide, and
propose a deep recommendation model for it. An et al.~\cite{an2024nissist} build
a multi-agent copilot that extracts actionable steps from unstructured
troubleshooting guides and proposes mitigation plans live. These systems and
\system{} are complementary halves of the same loop: guide recommendation
consumes institutional knowledge during an incident, while postmortem generation
\emph{produces} the institutional knowledge that later guides are written from.
A concrete implication of our results is that a high-quality, machine-readable
postmortem corpus is a prerequisite for the retrieval systems that the
prospective line of work depends on.

\subsection{Multi-Document and Conversational Summarization}

Fusing heterogeneous text is well studied. Multi-document summarization
addresses redundancy and contradiction across sources~\cite{fabbri2019multinews},
and retrieval-augmented generation grounds outputs in retrieved evidence to
improve factuality~\cite{lewis2020rag,gao2023ragsurvey}. Meeting and dialogue
summarization is directly relevant to our bridge-call evidence: QMSum
formalizes query-based summarization over long, multi-party
meetings~\cite{zhong2021qmsum}, and SAMSum characterizes the distinct
difficulties of informal, multi-speaker chat~\cite{gliwa2019samsum}. Both
literatures document exactly the failure modes we observe on bridge data---
speaker attribution errors, temporal confusion, and the tendency to summarize
what was \emph{said} rather than what was \emph{decided}.

Our contribution is orthogonal to the modeling advances in this literature. We
do not propose a better summarizer; we characterize the marginal value of each
input to a fixed summarizer, which is the question a practitioner faces when
deciding whether a given source is worth acquiring.

\subsection{Agent Orchestration and Tool Use}

Chain-of-thought prompting~\cite{wei2022cot} and its successors established that
decomposition improves LLM reasoning. ReAct~\cite{yao2023react} interleaves
reasoning with external actions; Reflexion~\cite{shinn2023reflexion} adds a
verbal self-critique loop stored in episodic memory;
Toolformer~\cite{schick2023toolformer} learns tool invocation directly; and
multi-agent debate~\cite{du2024debate} improves factuality through adversarial
deliberation among model instances.

\system{} adopts deliberately lightweight orchestration: sequential section-wise
generation over a shared, reconciled state, with a human rather than a model in
the critique role. This is a considered choice. Debate-style deliberation
optimizes for consensus among models, which in a safety-critical retrospective
risks manufacturing agreement about facts that no source supports. Our
section-wise loop is structurally closer to Reflexion's memory write-back than
to debate, with the crucial difference that the reflection is authored by the
accountable human and is written into the \emph{evidence}, so it constrains all
subsequent generation rather than merely informing a retry.

\subsection{Evaluating Generated Text and Grounding}

Judge-based evaluation using strong LLMs is now a standard proxy for human
preference, with well-characterized position, verbosity, and self-enhancement
biases~\cite{zheng2023judging,liu2023geval}. Atomic-fact decomposition enables
fine-grained factual-precision scoring by verifying individually checkable
claims against a knowledge source~\cite{min2023factscore}. Entailment-based
methods detect summary inconsistency directly~\cite{laban2022summac}, and
QA-based protocols measure whether generated text answers the questions its
sources support~\cite{durmus2020feqa,fabbri2022qafacteval}. RAG-specific
frameworks such as RAGAS~\cite{es2024ragas} and ARES~\cite{saadfalcon2024ares}
combine faithfulness and relevance judgments, and $n$-gram and embedding
overlap metrics~\cite{lin2004rouge,zhang2020bertscore} remain useful as cheap
regression signals.

We deliberately instantiate one metric from three different families rather
than tuning a single one, because each family has a known blind spot that the
others do not share: judges reward fluency, precision metrics reward brevity,
and recall metrics reward exhaustiveness. Section~\ref{sec:eval_why} formalizes
this argument, and Section~\ref{sec:res_hitl} shows a case where the three
metrics move in different directions for a diagnosable reason.

\subsection{Human-in-the-Loop and Interactive Generation}

Learning from human feedback is foundational to modern
alignment~\cite{christiano2017preferences,ouyang2022instructgpt}, and
mixed-initiative interface design established long ago that the value of a
human--agent partnership depends on where the handoff
occurs~\cite{horvitz1999mixed}. Most interactive generation systems apply human
feedback to the \emph{output}: the human edits text, or ranks candidate texts,
and the edit is consumed once.

\system{} moves the intervention point upstream. Corrections are applied to the
shared evidence pool, so a single correction (i)~propagates to every section
generated afterward, (ii)~survives full regeneration of the document, and
(iii)~accumulates across review sessions into a richer pool than any automated
configuration produces. Section~\ref{sec:res_hitl} shows that this is not a
cosmetic distinction: it is responsible for the largest single recall gain we
measured, and it raises precision at the same time.

\subsection{Handling Sensitive Operational and Workplace Data}

Incident evidence is unusually sensitive: bridge transcripts contain identified
speech by named employees, chat contains customer identifiers, and email
contains commercial impact statements. The most direct risk for a generative
system is that content used to train a model can later be emitted by it.
Language models are known to memorize and regurgitate training
data~\cite{carlini2021extracting,carlini2023quantifying}, and pre-trained
models demonstrably retain personal information from their
corpora~\cite{huang2022leaking}. This literature is the reason \system{} uses
models on a strictly inference-only basis and never trains on incident content.

We make no privacy-mechanism contribution. What we do contribute is an explicit
account of the handling constraints that shaped the work and the reporting
limits that follow from them (Section~\ref{sec:privacy}). We think this belongs
in a systems paper of this kind: the reason bridge evidence had gone
unexploited for so long is not that nobody wanted it, but that nobody had an
end-to-end handling story for it.

%=============================================================================
\section{The \system{} System}
\label{sec:method}

\subsection{Overview}
\label{sec:overview}

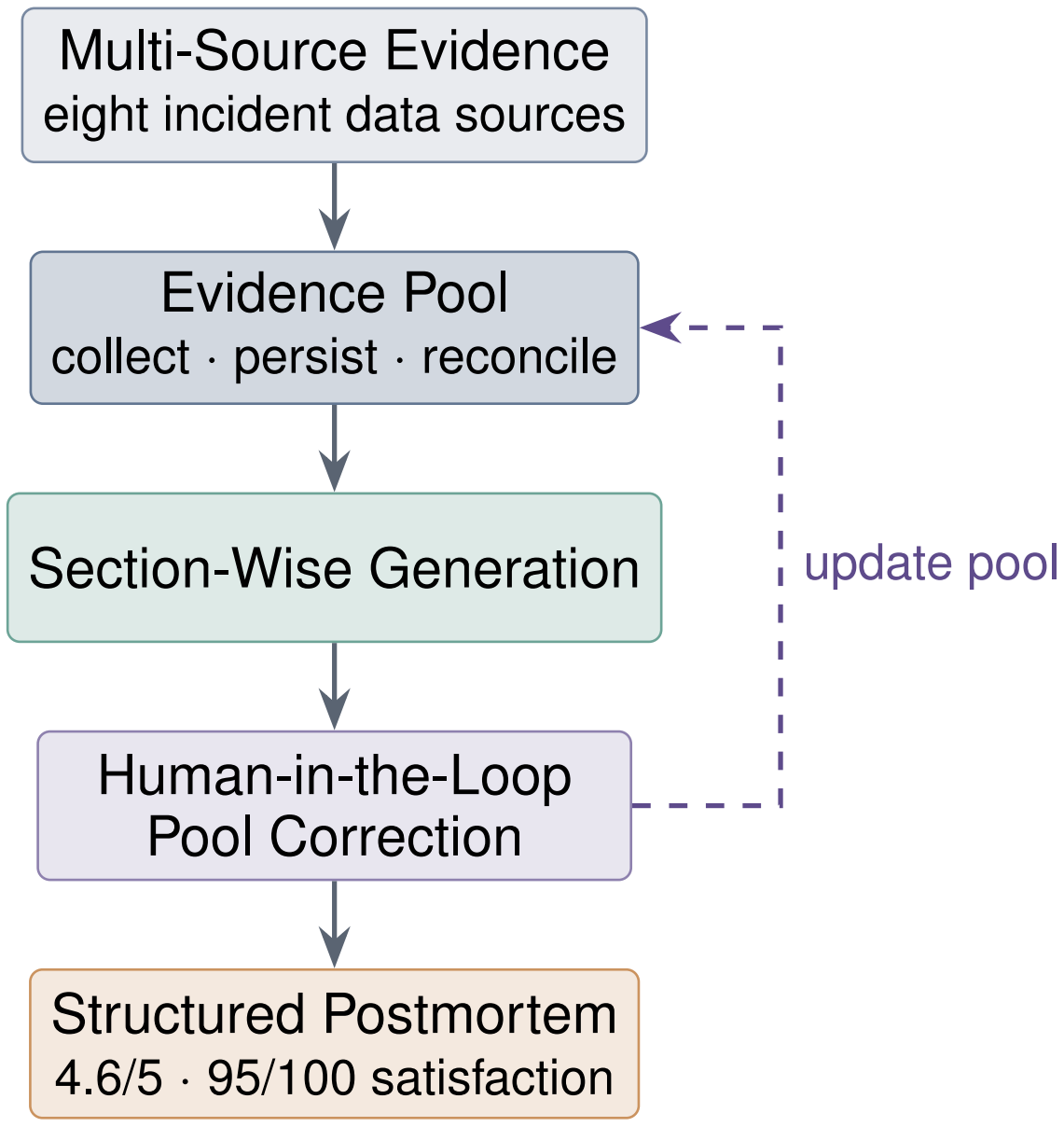
\begin{figure}[t]
    \centering
    \resizebox{0.86\columnwidth}{!}{%
    \begin{tikzpicture}[
        node distance=0.5cm,
        box/.style={rectangle, draw=inkG!60, rounded corners=2pt,
                    minimum width=3.4cm, minimum height=0.85cm, align=center,
                    font=\small\sffamily},
        arrow/.style={-{Stealth[length=2.4mm]}, thick, inkG},
    ]
        \node[box, fill=inkA!10, draw=inkA!60] (sources)
          {Multi-Source Evidence\\{\footnotesize eight incident data sources}};
        \node[box, fill=inkA!20, draw=inkA!70, below=of sources] (pool)
          {Evidence Pool\\{\footnotesize collect $\cdot$ persist $\cdot$ reconcile}};
        \node[box, fill=inkB!16, draw=inkB!70, below=of pool] (generate)
          {Section-Wise Generation};
        \node[box, fill=inkD!14, draw=inkD!70, below=of generate] (hitl)
          {Human-in-the-Loop\\Pool Correction};
        \node[box, fill=inkC!14, draw=inkC!70, below=of hitl] (pm)
          {Structured Postmortem\\{\footnotesize 4.6/5 $\cdot$ 95/100 satisfaction}};

        \draw[arrow] (sources) -- (pool);
        \draw[arrow] (pool) -- (generate);
        \draw[arrow] (generate) -- (hitl);
        \draw[arrow] (hitl) -- (pm);
        \draw[arrow, dashed, inkD] (hitl.east) -- ++(0.85,0)
              |- node[right, font=\footnotesize\sffamily, pos=0.25]
              {update pool} (pool.east);
    \end{tikzpicture}%
    }
    \caption{End-to-end \system{} pipeline. Eight incident sources are collected
    and persisted into a reconciled evidence pool; the postmortem is generated
    section by section; and the OCE's corrections are written back into the pool
    (dashed loop) rather than into the generated text, so they compound across
    all downstream sections.}
    \label{fig:pipeline}
\end{figure}

\system{} transforms heterogeneous incident evidence into a structured
postmortem in three stages (Figure~\ref{fig:pipeline}):

\begin{enumerate}
  \item \textbf{Data collection and persistence} assembles eight sources into a
        durable, incident-keyed evidence pool, eagerly capturing volatile
        bridge data before it expires.
  \item \textbf{Section-wise generation} produces the postmortem one section at
        a time from the reconciled pool, accumulating previously generated
        sections as context.
  \item \textbf{Human-in-the-loop pool correction} lets the accountable OCE
        review each section and write corrections back into the pool before
        subsequent sections are generated.
\end{enumerate}

The system is delivered as a command-line--native skill so that it runs inside
the terminal environment OCEs already use during incident response, and it
reaches the incident and workplace back ends through tool servers exposed over
the Model Context Protocol, so no bespoke integration is required per data
source.

\subsection{Data Sources}
\label{sec:sources}

\system{} draws on eight sources spanning structured metadata, machine-%
synthesized content, and raw human communication (Table~\ref{tab:sources}). The
three that were historically inaccessible---bridge recap, bridge chat, and raw
bridge transcript---are precisely the ones carrying live resolution context,
which is what motivates the collection effort described next. We group them into
three tiers by the register of evidence they carry, because the tiers behave
very differently in the cumulative study.

\begin{table}[H]
    \centering
    \caption{Incident evidence sources consumed by \system{}. Source names are
    generalized; the tiering reflects evidentiary register, not system of
    origin.}
    \label{tab:sources}
    \footnotesize
    \setlength{\tabcolsep}{4pt}
    \begin{tabular}{@{}l l p{3.05cm}@{}}
        \toprule
        \textbf{Code} & \textbf{Source} & \textbf{Content} \\
        \midrule
        \multicolumn{3}{@{}l}{\textit{Tier 1 --- structured and synthesized}}\\
        \source{IMD} & Incident Metadata      & Title, severity, ownership, timestamps \\
        \source{IAS} & Incident AI Summary    & Milestones, impact, candidate root cause \\
        \midrule
        \multicolumn{3}{@{}l}{\textit{Tier 2 --- bridge (live resolution context)}}\\
        \source{BRC} & Bridge Recap           & Chunk summaries, decisions, actions \\
        \source{BCH} & Bridge Chat            & In-call links, commands, findings \\
        \source{TRT} & Raw Transcript         & Verbatim bridge-call transcript \\
        \midrule
        \multicolumn{3}{@{}l}{\textit{Tier 3 --- workplace collaboration}}\\
        \source{WCH} & Workplace Chat         & Troubleshooting and coordination threads \\
        \source{WML} & Workplace Mail         & Escalations, impact communications \\
        \source{RCH} & Raw Chat Stream        & Verbatim channel chat stream \\
        \bottomrule
    \end{tabular}
\end{table}

\subsection{Eager Collection and Persistence}
\label{sec:collection}

Bridge evidence is the highest-signal source and also the most fragile. The
chat and transcript APIs backing bridge calls in our environment purge content
approximately \textbf{three to four weeks} after the call, and a substantial
share of incidents are not postmortemed inside that window. An agent that reads
bridge data on demand therefore exhibits a particularly damaging failure mode:
it does not error, it silently produces a lower-quality postmortem grounded on
Tier-1 sources alone, and nothing in the output signals that the best evidence
was missing.

We therefore built a dedicated collection skill that runs \emph{eagerly}---at
or shortly after incident resolution, decoupled from postmortem authoring---and
captures bridge chat, transcript, and recap alongside metadata, machine
summaries, and workplace signals, persisting all of it to durable storage keyed
by incident identifier. Collection is parallelized across the workplace and
call-platform API flows, respects the caller's role-based access control so the
agent can never widen a user's effective permissions, and emits an auditable
session log for every retrieval. Establishing compliant access to bridge data
in the first place---the barrier that had blocked seven or more adjacent
organizations---was achieved by integrating with the platform's existing
transcript pipeline rather than by building a parallel capture path, so that
consent, retention, and legal-hold semantics are inherited rather than
reimplemented.

Persisting bridge evidence before expiry is what converts bridge grounding from
best-effort into a reliable precondition, and it is a hard prerequisite for the
gains reported in Section~\ref{sec:results}.

\subsection{Pool Reconciliation}
\label{sec:pool}

Collected sources are reconciled into a unified pool before any generation
occurs. Reconciliation performs four operations. \emph{Deduplication} collapses
claims that appear in several sources, retaining a provenance list per claim so
that downstream generation can cite the strongest supporting source.
\emph{Normalization} maps all timestamps to a single timezone and total order,
and canonicalizes service, team, and role references. \emph{Conflict
resolution} applies source-reliability heuristics---structured \source{IMD}
timestamps outrank timestamps asserted verbally in \source{TRT}, and an explicit
statement in \source{BCH} outranks an inferred claim in \source{IAS}---falling
back to LLM adjudication with both candidate claims and their provenance in
context when the heuristics do not decide. \emph{Compression} applies LLM
preprocessing to verbose bridge evidence, reducing token volume by 70--80\%
while preserving the underlying facts, which keeps each per-section generation
call within a focused context budget without discarding evidence outright.

The pool is the single mutable state of the system. This matters: because
everything downstream reads from the pool and nothing else, an edit to the pool
is the only intervention that is guaranteed to affect the entire document.

\subsection{Section-Wise Generation}
\label{sec:sectionwise}

Rather than emitting the postmortem in a single pass, \system{} generates
sections sequentially in the canonical order: Impact, Detection, Timeline, Root
Cause, Mitigation, Prevention, Lessons Learned, Action Items. For section
$s_i$, the generation context is the full reconciled pool $P$ together with all
previously generated sections:
\[
  s_i \;=\; g\bigl(P,\; \{s_1,\dots,s_{i-1}\}\bigr),
\]
where $g$ is a single LLM call with a section-specific prompt.

Three properties follow. First, each prompt can target the evidence and
structure specific to that section---the Timeline prompt asks for chronological
reconciliation and is given the normalized event list, while the Action Items
prompt is instructed to emit only follow-ups with an explicit owner and an
explicit grounding claim. Second, each call stays within a focused context
budget, so no single call must attend over the entire pool at once. Third,
later sections observe earlier ones and are instructed not to contradict them,
which enforces cross-document coherence that single-pass generation achieves
only incidentally.

Section-wise generation is a pure orchestration change: it consumes no
additional evidence. Section~\ref{sec:res_sectionwise} shows it nonetheless
improves quality by $+0.33$.

\subsection{Human-in-the-Loop Pool Correction}
\label{sec:hitl}

After each section is generated, the OCE reviews it against the underlying
evidence and supplies corrections. Corrections take four recurring forms:
confirming a fact the model hedged on, tightening timeline precision,
clarifying impact scope, and supplying context that never reached any system of
record---most commonly the rationale behind an escalation decision.

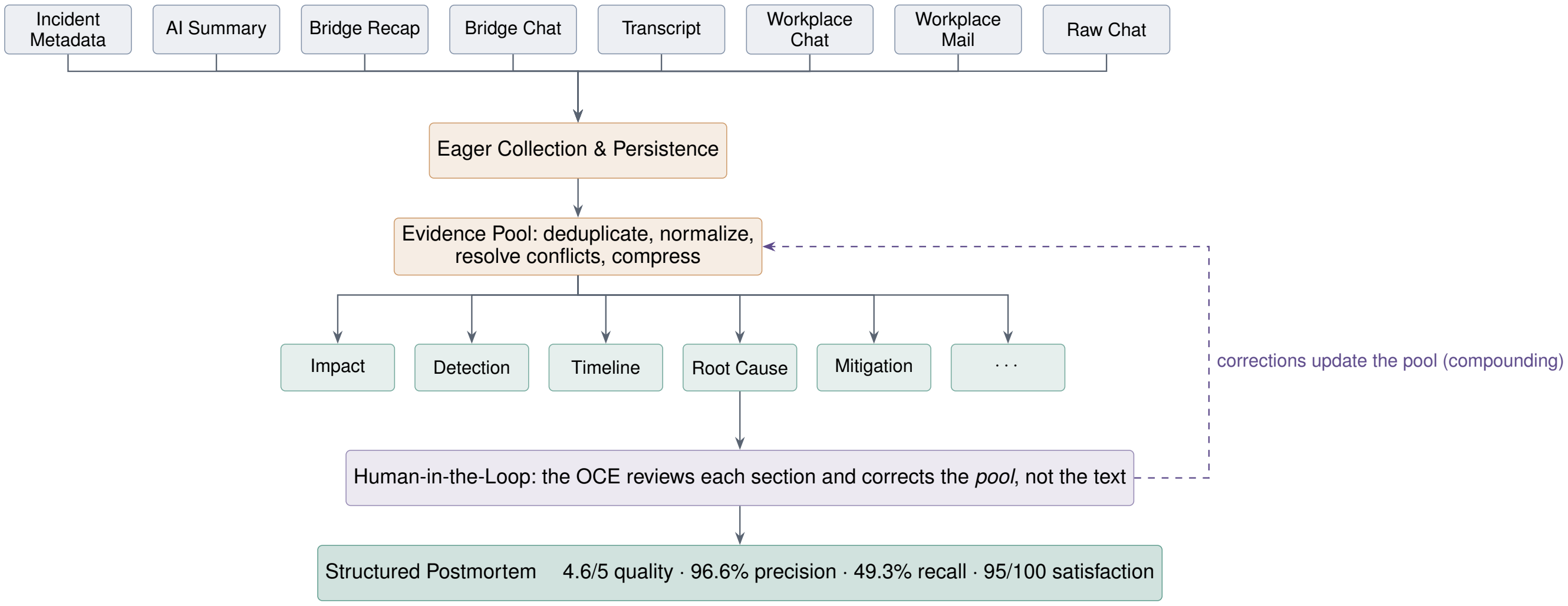
\begin{figure*}[t]
    \centering
    \resizebox{0.97\textwidth}{!}{%
    \begin{tikzpicture}[
        node distance=0.7cm and 0.5cm,
        src/.style={rectangle, draw=inkA!55, rounded corners=2pt, fill=inkA!8,
                    minimum width=1.95cm, minimum height=0.75cm, align=center,
                    font=\footnotesize\sffamily},
        proc/.style={rectangle, draw=inkC!65, rounded corners=2pt, fill=inkC!12,
                     minimum width=3.6cm, minimum height=0.85cm, align=center,
                     font=\small\sffamily},
        gen/.style={rectangle, draw=inkB!65, rounded corners=2pt, fill=inkB!12,
                    minimum width=1.75cm, minimum height=0.72cm, align=center,
                    font=\footnotesize\sffamily},
        hit/.style={rectangle, draw=inkD!65, rounded corners=2pt, fill=inkD!12,
                    minimum width=8.4cm, minimum height=0.85cm, align=center,
                    font=\small\sffamily},
        outbox/.style={rectangle, draw=inkB!75, rounded corners=2pt, fill=inkB!22,
                    minimum width=8.4cm, minimum height=0.85cm, align=center,
                    font=\small\sffamily},
        arrow/.style={-{Stealth[length=2mm]}, semithick, inkG},
        darrow/.style={-{Stealth[length=2mm]}, semithick, dashed, inkD},
    ]
        \node[src] (imd) {Incident\\Metadata};
        \node[src, right=0.32cm of imd] (ias) {AI Summary};
        \node[src, right=0.32cm of ias] (brc) {Bridge Recap};
        \node[src, right=0.32cm of brc] (bch) {Bridge Chat};
        \node[src, right=0.32cm of bch] (trt) {Transcript};
        \node[src, right=0.32cm of trt] (wch) {Workplace\\Chat};
        \node[src, right=0.32cm of wch] (wml) {Workplace\\Mail};
        \node[src, right=0.32cm of wml] (rch) {Raw Chat};

        \node[proc, below=1.05cm of bch, xshift=1.0cm] (collect)
          {Eager Collection \& Persistence};
        \node[proc, below=0.6cm of collect] (pool)
          {Evidence Pool: deduplicate, normalize,\\resolve conflicts, compress};

        \node[gen, below=1.05cm of pool, xshift=-3.7cm] (s1) {Impact};
        \node[gen, right=0.3cm of s1] (s2) {Detection};
        \node[gen, right=0.3cm of s2] (s3) {Timeline};
        \node[gen, right=0.3cm of s3] (s4) {Root Cause};
        \node[gen, right=0.3cm of s4] (s5) {Mitigation};
        \node[gen, right=0.3cm of s5] (s6) {$\cdots$};

        \node[hit, below=0.9cm of s4] (hitl)
          {Human-in-the-Loop: the OCE reviews each section and corrects the
           \emph{pool}, not the text};
        \node[outbox, below=0.6cm of hitl] (output)
          {Structured Postmortem \quad 4.6/5 quality $\cdot$ 96.6\% precision
           $\cdot$ 49.3\% recall $\cdot$ 95/100 satisfaction};

        \foreach \s in {imd,ias,brc,bch,trt,wch,wml,rch} {
            \draw[arrow] (\s.south) -- ++(0,-0.26) -| (collect.north);
        }
        \draw[arrow] (collect) -- (pool);
        \foreach \x in {s1,s2,s3,s4,s5,s6} {
            \draw[arrow] (pool.south) -- ++(0,-0.3) -| (\x.north);
        }
        \draw[arrow] (s4.south) -- (hitl.north);
        \draw[arrow] (hitl) -- (output);
        \draw[darrow] (hitl.east) -| ++(1.15,0) |-
          node[right, font=\footnotesize\sffamily, pos=0.25]
          {corrections update the pool (compounding)} (pool.east);
    \end{tikzpicture}%
    }
    \caption{Detailed orchestration. All eight sources are collected,
    persisted, and reconciled into a single evidence pool. Section-wise
    generation reads only from that pool plus previously generated sections.
    HITL corrections are written back into the pool (dashed loop), so one
    correction propagates to every downstream section, survives regeneration,
    and accumulates across review sessions---the mechanism responsible for the
    largest observed recall gain.}
    \label{fig:orchestration}
\end{figure*}

Crucially, corrections are applied to the \textbf{pool}, not to the generated
prose (Figure~\ref{fig:orchestration}). Formally, a correction $c$ updates the
pool $P \mapsto P' = P \oplus c$, and every subsequent section is generated as
$s_j = g(P', \{s_1,\dots,s_{j-1}\})$. Writing back to the pool has three
consequences that text editing does not:

\begin{enumerate}
  \item \textbf{Propagation.} A single correction benefits every section
        generated afterward. Correcting the mitigation start time once fixes it
        in Timeline, Mitigation, and Lessons Learned simultaneously.
  \item \textbf{Durability.} The correction survives full regeneration. If the
        document is rebuilt---after a prompt change, a model upgrade, or a
        late-arriving source---the human's knowledge is still there.
  \item \textbf{Accumulation.} Corrections compose across review sessions, so
        the pool for a reviewed incident is strictly richer than anything the
        automated pipeline can produce.
\end{enumerate}

We refer to this collectively as \emph{compounding}, and
Section~\ref{sec:res_hitl} isolates it as the source of the largest single
recall gain in the study.

%=============================================================================
\section{Data Handling and Disclosure}
\label{sec:privacy}

Incident evidence is among the most sensitive data an operations organization
holds. Bridge transcripts are identified speech by named employees; bridge and
channel chat contain customer and tenant identifiers, internal hostnames, and
pasted query output; escalation mail contains commercial impact statements.
Building a generative agent over this corpus is therefore as much a governance
problem as an engineering one. This section states how the system handles that
data, and what we can and cannot report about it.

\subsection{Disclosure Channels}

We consider three channels by which content could reach an audience it was not
intended for. \textbf{(T1) Artifact disclosure}: the generated postmortem
circulates more widely than its sources, so evidence that was access-controlled
at the source can become effectively public within the organization.
\textbf{(T2) Model-mediated disclosure}: if incident text were used to train or
fine-tune a model, that model could memorize and later emit it; this risk is
well documented for language
models~\cite{carlini2021extracting,carlini2023quantifying,huang2022leaking}.
\textbf{(T3) Reporting disclosure}: results published about a corpus of
incidents can reveal detail about individual incidents, particularly for rare,
high-severity events identifiable from a small number of attributes.

\subsection{How the System Handles Data}

\rih{Scope-limited retrieval under existing access control}
The agent retrieves only sources linked to the incident under analysis, and
only within the invoking user's existing role-based permissions; it cannot
widen a user's effective access. Collection runs inside the environment that
already holds the data, no content is exported to any external system, and
every retrieval is logged with its requesting identity and scope. Access to
bridge data was established by integrating with the platform's existing
transcript pipeline rather than by building a parallel capture path, so
consent, retention, and legal-hold semantics are inherited rather than
reimplemented.

\rih{Inference-only model use}
\system{} uses frozen, instruction-tuned models through inference-only
endpoints with no training retention. Incident content is never used to update
model weights, which addresses T2 by construction rather than by mitigation.

\rih{Grounding as a containment property}
Because generation is constrained to the reconciled pool, and action items are
emitted only with an explicit grounding claim, the system does not introduce
facts from model priors into the organizational record. This is primarily a
correctness property, but it also bounds the content of the artifact by the
content of the pool.

\rih{Human review before publication}
The OCE remains the accountable author and reviews every section before the
postmortem enters the system of record. This is the practical control on T1: a
human, not the agent, decides what is appropriate to circulate.

\subsection{What We Report}

All quantitative results in this paper are corpus-level aggregates. We report
no per-incident results, no per-team or per-service breakdowns, and no content
drawn from any individual incident. The manuscript itself has likewise been
generalized: product, service, team, and internal-system names are replaced
with functional descriptors; no verbatim excerpt of any transcript, chat
message, email, or postmortem appears anywhere in the paper; and all
illustrative examples are synthetic constructions that match the \emph{form} of
real evidence without reproducing any instance of it. Where prior internal
efforts are referenced, they are described by count and function rather than by
name.

\begin{keyfinding}[title={Governance takeaway}]
The reason bridge-call evidence had gone unused for years is not that its value
was unknown---it is that no team had an end-to-end handling story for it.
Establishing that story by inheriting the platform's existing consent,
retention, and access semantics, rather than standing up a parallel capture
path, is what made the access request tractable. It is the most transferable
part of this work.
\end{keyfinding}

%=============================================================================
\section{Evaluation Framework}
\label{sec:evaluation}

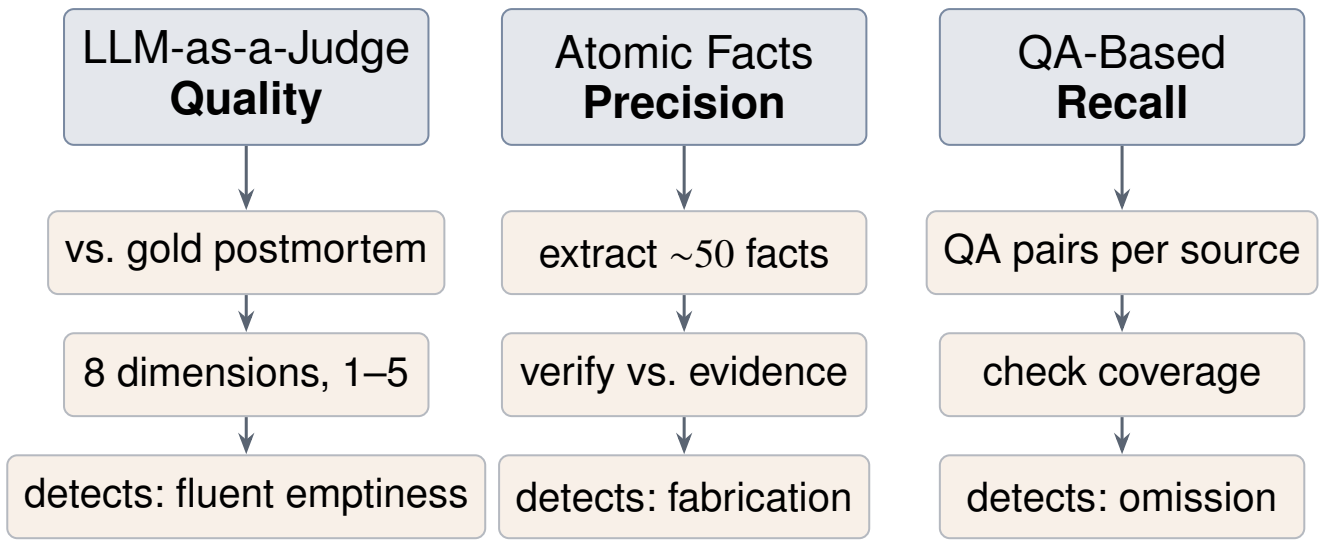
\begin{figure}[t]
    \centering
    \resizebox{0.98\columnwidth}{!}{%
    \begin{tikzpicture}[
        node distance=0.45cm and 0.5cm,
        fam/.style={rectangle, draw=inkA!60, rounded corners=2pt, fill=inkA!12,
                    minimum width=2.55cm, minimum height=0.95cm, align=center,
                    font=\small\sffamily},
        meth/.style={rectangle, draw=inkG!45, rounded corners=2pt, fill=inkC!10,
                     minimum width=2.55cm, minimum height=0.58cm, align=center,
                     font=\footnotesize\sffamily},
        arrow/.style={-{Stealth[length=1.5mm]}, semithick, inkG},
    ]
        \node[fam] (f1) {LLM-as-a-Judge\\\textbf{Quality}};
        \node[fam, right=0.5cm of f1] (f2) {Atomic Facts\\\textbf{Precision}};
        \node[fam, right=0.5cm of f2] (f3) {QA-Based\\\textbf{Recall}};

        \node[meth, below=0.45cm of f1] (m1a) {vs.\ gold postmortem};
        \node[meth, below=0.26cm of m1a] (m1b) {8 dimensions, 1--5};
        \node[meth, below=0.26cm of m1b] (m1c) {detects: fluent emptiness};

        \node[meth, below=0.45cm of f2] (m2a) {extract ${\sim}50$ facts};
        \node[meth, below=0.26cm of m2a] (m2b) {verify vs.\ evidence};
        \node[meth, below=0.26cm of m2b] (m2c) {detects: fabrication};

        \node[meth, below=0.45cm of f3] (m3a) {QA pairs per source};
        \node[meth, below=0.26cm of m3a] (m3b) {check coverage};
        \node[meth, below=0.26cm of m3b] (m3c) {detects: omission};

        \draw[arrow] (f1) -- (m1a); \draw[arrow] (m1a) -- (m1b);
        \draw[arrow] (m1b) -- (m1c);
        \draw[arrow] (f2) -- (m2a); \draw[arrow] (m2a) -- (m2b);
        \draw[arrow] (m2b) -- (m2c);
        \draw[arrow] (f3) -- (m3a); \draw[arrow] (m3a) -- (m3b);
        \draw[arrow] (m3b) -- (m3c);
    \end{tikzpicture}%
    }
    \caption{Three-metric evaluation framework. Each family detects a failure
    mode the others are blind to. Agreement across families, not the value of
    any single metric, is our confidence signal.}
    \label{fig:evalframework}
\end{figure}

Every configuration is evaluated with three metrics drawn from three different
families, each targeting a different failure mode
(Figure~\ref{fig:evalframework}).

\subsection{LLM-as-a-Judge (Quality)}
\label{sec:eval_judge}

When a human-written postmortem exists for an incident, it serves as the gold
reference. A judge model scores the generated postmortem on eight dimensions on
a 1--5 scale: factual alignment with the reference, coverage of critical facts,
chronological coherence, root-cause and contributing-factor quality,
impact-and-mitigation clarity, action-item specificity, self-sufficiency, and
overall writing clarity. The judge is instructed to prioritize factual
correctness over style, to penalize unsupported claims explicitly, and to return
structured JSON containing per-dimension scores together with named strengths,
weaknesses, missing facts, and unsupported claims. Following the known biases of
judge-based evaluation~\cite{zheng2023judging,liu2023geval}, we fix presentation
order and prompt the judge to reason before scoring. This metric captures
holistic quality, but on its own it is lenient toward fluent text that quietly
omits or fabricates facts.

\subsection{Atomic Fact Checking (Precision)}
\label{sec:eval_precision}

To measure hallucination directly, we decompose each generated postmortem into
approximately fifty atomic, independently checkable claims---for example
``the incident began at \textsf{02:00}~UTC'' or ``the owning team was
\textsf{Service-B-Eng}''---and verify each against the source evidence, in the
spirit of atomic factual-precision scoring~\cite{min2023factscore}. Precision is
the fraction of asserted claims that are supported. This metric is unforgiving
of fabrication and is the metric we would gate a production rollout on. Its
blind spot is symmetric to the judge's: it says nothing at all about what the
postmortem omitted, and a terse, heavily hedged document scores near-perfectly.

\subsection{QA-Based Evaluation (Recall)}
\label{sec:eval_recall}

To measure coverage, we extract grounded question--answer pairs from each source
across five categories---impact, timeline, mitigation, root cause, and
follow-up/ownership---and test whether the generated postmortem answers them
correctly, following QA-based evaluation
practice~\cite{durmus2020feqa,fabbri2022qafacteval,es2024ragas}. Recall is the
fraction of source-derived questions the postmortem can answer.

One property of this metric deserves emphasis because it drives the most
counterintuitive result in the paper. The question set is \emph{source-relative}:
it grows as sources are added. Adding a rich new source therefore adds many new
questions to the denominator simultaneously, and recall can \emph{fall} at the
moment a valuable source is introduced, before later stages of the pipeline
learn to answer the expanded question set. Recall is thus a demanding measure of
completeness relative to everything currently known, not an absolute measure of
document length or detail.

\subsection{Why Three Metrics}
\label{sec:eval_why}

No single metric is sufficient, and each one has a degenerate optimum.
Optimizing quality alone rewards fluent prose that may omit or invent facts.
Optimizing precision alone rewards a terse, hedged postmortem that says almost
nothing and hallucinates nothing. Optimizing recall alone rewards exhaustive
evidence dumps that may be inaccurate and are certainly unreadable. The three
are in productive tension---precision and recall in particular trade off
directly---so we report all three for every configuration.

Our decision rule is agreement, not aggregation. We deliberately do not combine
the three into a single score, because doing so would let a gain on one mask a
regression on another. When two or three metrics move together we treat the
change as a genuine improvement; when they diverge, we treat the divergence as a
diagnostic signal and look for the mechanism.
Section~\ref{sec:res_hitl} contains exactly such a case.

%=============================================================================
\section{Results}
\label{sec:results}

\subsection{Cumulative Source Addition (RQ1)}
\label{sec:res_cumulative}

\begin{figure}[t]
\centering
\resizebox{\columnwidth}{!}{%
\begin{tikzpicture}
\begin{axis}[
    name=mainaxis,
    width=7.6cm, height=5.3cm,
    ybar, bar width=11pt,
    ymin=0, ymax=5.6,
    ylabel={\footnotesize Quality (1--5)},
    ylabel style={font=\footnotesize, color=inkA},
    ytick={0,1,2,3,4,5},
    yticklabel style={font=\scriptsize, color=inkA},
    symbolic x coords={c0,c1,c2,c3,c4,c5},
    xtick=data,
    xticklabels={AI Sum.,{+Transcript},{+Br.\ Chat},{+Workplace},{+Section-wise},{+HITL}},
    xticklabel style={font=\scriptsize, rotate=22, anchor=east},
    axis y line*=left, axis x line*=bottom,
    enlarge x limits=0.11,
    tick align=outside,
    nodes near coords, nodes near coords style={font=\tiny, color=inkA},
    every node near coord/.append style={/pgf/number format/fixed,
        /pgf/number format/precision=1, /pgf/number format/fixed zerofill},
]
\addplot[draw=inkA!80, fill=inkA!35] coordinates
  {(c0,3.0) (c1,3.7) (c2,4.2) (c3,4.4) (c4,4.6) (c5,4.6)};
\end{axis}

\begin{axis}[
    at={(mainaxis.south west)}, anchor={south west},
    width=7.6cm, height=5.3cm,
    ymin=0, ymax=112,
    ylabel={\footnotesize Precision / Recall (\%)},
    ylabel style={font=\footnotesize, color=inkG},
    ytick={0,25,50,75,100},
    yticklabel style={font=\scriptsize, color=inkG},
    symbolic x coords={c0,c1,c2,c3,c4,c5},
    xtick=\empty,
    axis y line*=right, axis x line=none,
    enlarge x limits=0.11,
    legend style={at={(0.5,1.04)}, anchor=south, legend columns=3,
                  font=\scriptsize, draw=none, fill=none, column sep=6pt},
]
\addplot[color=inkB, mark=*, mark size=1.6pt, thick] coordinates
  {(c0,88.5) (c1,96.6) (c2,95.1) (c3,95.6) (c4,94.2) (c5,96.6)};
\addlegendentry{Precision}
\addplot[color=inkE, mark=square*, mark size=1.6pt, thick, dashed] coordinates
  {(c0,33.3) (c1,20.9) (c2,29.6) (c3,38.4) (c4,39.4) (c5,49.3)};
\addlegendentry{Recall}
\addlegendimage{ybar, ybar legend, draw=inkA!80, fill=inkA!35}
\addlegendentry{Quality}
\end{axis}
\end{tikzpicture}%
}
\caption{Cumulative source addition. Bars (left axis) show LLM-as-a-Judge
quality; lines (right axis) show atomic-fact precision and QA-based recall.
Quality rises monotonically. Precision jumps the moment bridge evidence is
introduced and stays high. Recall dips transiently at the transcript step
because the new source expands the question set faster than a single-pass draft
can answer it, then recovers and is maximized by the HITL pool-correction loop.}
\label{fig:cumulative}
\end{figure}
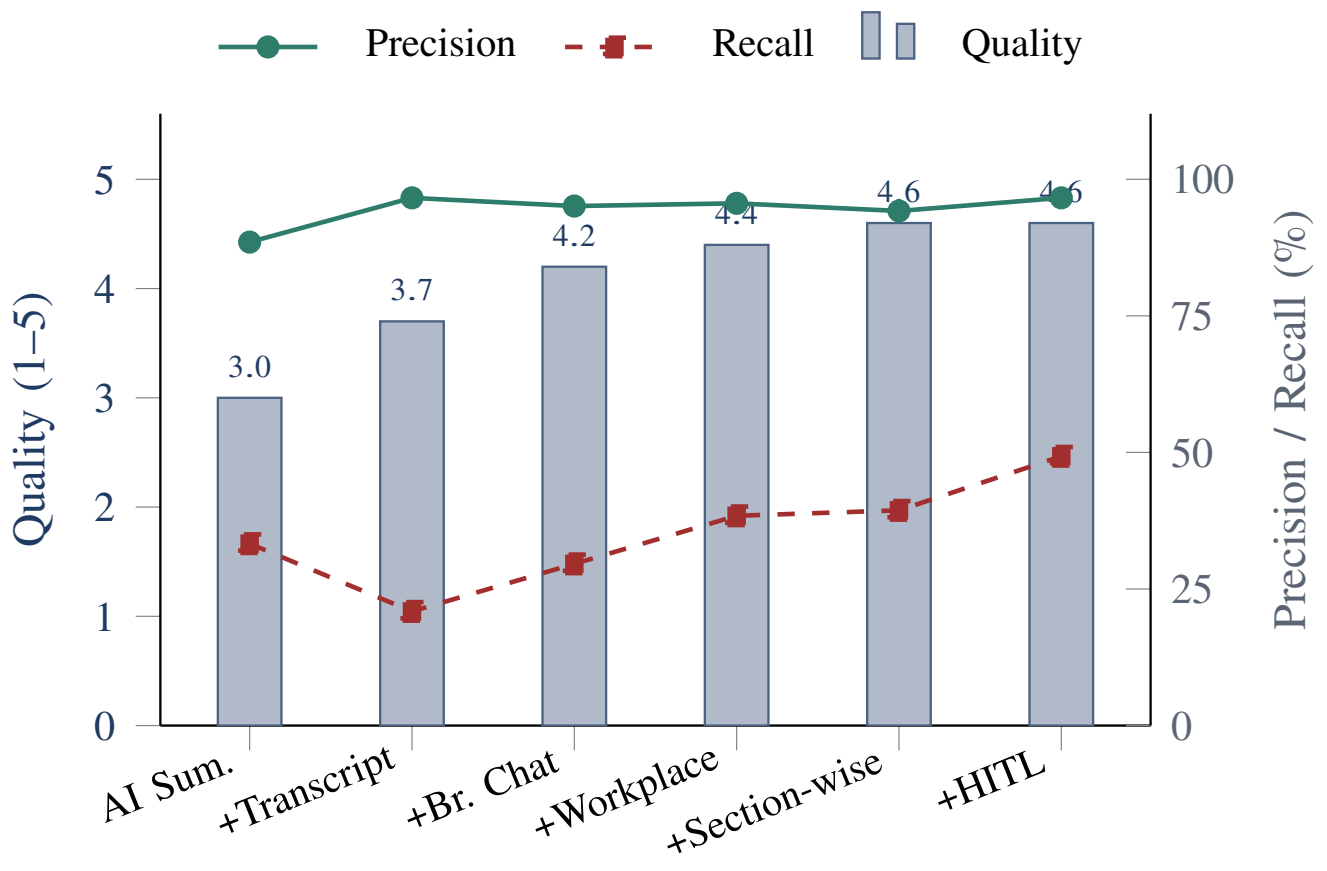

Table~\ref{tab:cumulative} and Figure~\ref{fig:cumulative} present the central
result. Starting from the incident AI-summary baseline, we add one higher-signal
input at a time, then layer the two orchestration techniques. Each row reports
all three metrics for that cumulative configuration; each row is a superset of
the row above it.

\begin{table}[H]
    \centering
    \caption{Cumulative source addition, then orchestration. Each row adds one
    input to the configuration above it. The final row is the full system.}
    \label{tab:cumulative}
    \footnotesize
    \setlength{\tabcolsep}{5pt}
    \begin{tabular}{@{}l c c c@{}}
        \toprule
        \textbf{Configuration} & \textbf{Quality} & \textbf{Precision} & \textbf{Recall} \\
        \midrule
        AI Summary (baseline)   & 3.0/5 & 88.5\% & 33.3\% \\
        \; + Bridge Transcript  & 3.7/5 & 96.6\% & 20.9\% \\
        \; + Bridge Chat        & 4.2/5 & 95.1\% & 29.6\% \\
        \; + Workplace Signals  & 4.4/5 & 95.6\% & 38.4\% \\
        \; + Section-Wise Gen.  & 4.6/5 & 94.2\% & 39.4\% \\
        \rowcolor{inkC!16}
        \; + Human-in-the-Loop  & \textbf{4.6/5} & \textbf{96.6\%} & \textbf{49.3\%} \\
        \bottomrule
    \end{tabular}
\end{table}

Two patterns dominate. First, \textbf{quality climbs monotonically} from 3.0/5
to 4.6/5 as evidence and orchestration accumulate; no addition ever costs
quality. Second, \textbf{precision jumps immediately} when bridge data is
introduced, from 88.5\% to 96.6\%, and remains in the 94--97\% band thereafter.
This is the opposite of the intuition that more raw, noisy evidence invites more
fabrication: bridge evidence grounds the model, giving it real material to cite
in place of plausible reconstruction. Recall is the most dynamic of the three
metrics and is analyzed in Section~\ref{sec:res_hitl}.

\subsection{Bridge Data Is the Dominant Lever}
\label{sec:res_bridge}

Bridge data is the single largest contributor to quality in the entire study.
Adding bridge transcript and bridge chat to the AI-summary baseline raises
quality from 3.0/5 to 4.2/5---a \textbf{${\sim}40\%$ relative improvement}---and
simultaneously lifts precision from 88.5\% into the 95--97\% range. No other
single addition comes close. The mechanism is that bridge calls contain
resolution context that exists nowhere else in the evidence landscape:

\begin{itemize}
  \item real-time troubleshooting decisions \emph{and the reasoning behind
        them}, including hypotheses that were considered and discarded;
  \item participant actions and escalation context as they occurred, rather
        than as later reconstructed;
  \item mitigation steps as actually executed, including the ones that did not
        work and were reverted;
  \item cross-team coordination dynamics that are entirely invisible to
        structured sources.
\end{itemize}

\begin{keyfinding}[title={RQ1}]
Evidence access, not model capability or prompt engineering, is the binding
constraint on automated postmortem quality. Bridge transcript and chat alone
account for a ${\sim}40\%$ relative quality gain---more than all remaining
sources and both orchestration techniques combined.
\end{keyfinding}

This finding is what justified the substantial engineering and compliance
investment in unlocking bridge access, and in the eager collection skill
(Section~\ref{sec:collection}) that persists bridge evidence before the
underlying APIs purge it. It also carries a transferable lesson: a team
considering an incident-summarization agent should spend its first quarter on
evidence access rather than on model selection.

\subsection{Section-Wise vs.\ Single-Pass Generation (RQ2)}
\label{sec:res_sectionwise}

Holding the evidence pool fixed and disabling human feedback entirely, we
compare single-pass generation against section-wise generation
(Table~\ref{tab:sectionwise}). Section-wise generation improves quality by
\textbf{$+0.33$} (4.38/5 $\rightarrow$ 4.71/5) purely by changing orchestration,
with no additional evidence and no additional human effort.

\begin{table}[H]
    \centering
    \caption{Generation strategy, with the evidence pool held fixed and HITL
    disabled.}
    \label{tab:sectionwise}
    \footnotesize
    \begin{tabular}{@{}l c c@{}}
        \toprule
        \textbf{Approach} & \textbf{Quality} & \textbf{$\Delta$} \\
        \midrule
        Single-pass generation  & 4.38/5 & --- \\
        \rowcolor{inkB!12}
        Section-wise generation & \textbf{4.71/5} & \textbf{$+0.33$} \\
        \bottomrule
    \end{tabular}
\end{table}

Two mechanisms explain the gain. Targeting each call at one section's evidence
and structure lets the prompt be specific---the Action Items prompt can demand
an owner and a grounding claim in a way a whole-document prompt cannot---which
reduces omission. And exposing earlier sections to later ones lets the model
avoid restating the timeline inconsistently in Mitigation and Lessons Learned,
which reduces internal contradiction. Both are failure modes we observed
qualitatively in single-pass drafts before measuring them.

\subsection{Human-in-the-Loop Pool Correction (RQ3)}
\label{sec:res_hitl}

HITL pool correction delivers the \textbf{largest single recall gain} in the
study: recall rises from 39.4\% to \textbf{49.3\%}, an absolute improvement of
\textbf{$+9.9$ points}, while precision is simultaneously restored to
\textbf{96.6\%} (Table~\ref{tab:cumulative}, highlighted row).

This dual movement is the signature of the pool-correction design, and it is
worth being precise about why it is unusual. Recall and precision normally trade
off: a system that answers more questions typically asserts more claims and
therefore risks more unsupported ones. Here both improve, because the added
claims are not model-generated---they are human-supplied grounded facts entering
the evidence pool. The OCE injects knowledge that no automated source captures
(undocumented mitigation steps, escalation rationale, timeline corrections),
which raises recall; and because those additions are true by construction, they
raise rather than dilute precision.

The design also explains the recall dynamics earlier in
Table~\ref{tab:cumulative}. Recall \emph{drops} to 20.9\% when bridge transcript
is first added. This looks like a regression and is not one. The transcript is
an extremely dense source, so it contributes a large number of new
source-derived questions to the denominator---far faster than a single-pass
draft grounded on a newly enlarged pool learns to answer them. Quality
($3.0 \rightarrow 3.7$) and precision ($88.5\% \rightarrow 96.6\%$) both rise at
the same step, which is exactly the cross-metric disagreement our framework was
designed to surface. Adding bridge chat and workplace signals then answers
progressively more of that expanded set ($29.6\%$, $38.4\%$), and HITL closes
the remaining gap by feeding the still-missing facts back into the pool.

\begin{keyfinding}[title={RQ3}]
\emph{Where} human feedback is applied matters more than how much of it there
is. Applying corrections to the shared evidence pool rather than to the
generated prose turns a one-off edit into a durable, compounding asset:
$+9.9$ recall points and a simultaneous return to $96.6\%$ precision, from a
review step the OCE was going to perform anyway.
\end{keyfinding}

\subsection{Comparison Against Available Alternatives}
\label{sec:res_competitor}

\begin{figure}[t]
\centering
\begin{tikzpicture}
\begin{axis}[
    xbar, width=0.86\columnwidth, height=4.1cm,
    xmin=0, xmax=5.6,
    xlabel={\footnotesize Gold-reference quality (1--5)},
    xlabel style={font=\footnotesize},
    xticklabel style={font=\scriptsize},
    symbolic y coords={ims,assistant,v1,v2},
    ytick={ims,assistant,v1,v2},
    yticklabels={{Production IMS agent},{General LLM assistant},{\system{} v1},{\system{} v2 (ours)}},
    yticklabel style={font=\scriptsize},
    bar width=10pt, bar shift=0pt,
    nodes near coords, nodes near coords style={font=\tiny},
    every node near coord/.append style={/pgf/number format/fixed,
        /pgf/number format/precision=1, /pgf/number format/fixed zerofill},
    axis x line*=bottom, axis y line*=left,
    enlarge y limits=0.22,
    xmajorgrids, grid style={inkG!18},
]
\addplot[draw=inkG!70, fill=inkG!25, bar shift=0pt] coordinates {(3.0,ims)};
\addplot[draw=inkD!70, fill=inkD!25, bar shift=0pt] coordinates {(3.5,assistant)};
\addplot[draw=inkC!70, fill=inkC!30, bar shift=0pt] coordinates {(4.2,v1)};
\addplot[draw=inkA!85, fill=inkA!45, bar shift=0pt] coordinates {(4.6,v2)};
\end{axis}
\end{tikzpicture}
\caption{Quality against available alternatives. The ordering tracks evidence
access and orchestration rather than model capability: the production agent sees
only structured metadata, the general assistant lacks bridge grounding, and v1
used single-pass generation without pool correction.}
\label{fig:competitor}
\end{figure}
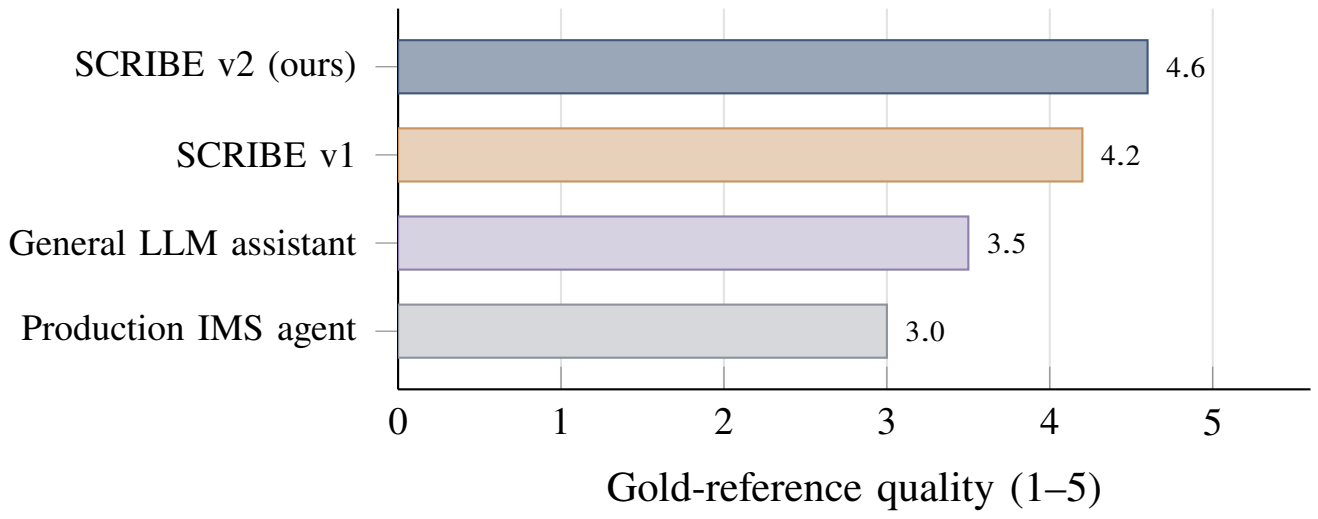

We benchmark \system{} against the postmortem-generation options actually
available to engineers in our environment, all evaluated with gold-reference
scoring on the same incidents (Table~\ref{tab:competitor} and
Figure~\ref{fig:competitor}). \system{}~v2 leads every alternative: $+0.4$ over
its own prior version, $+1.1$ over a general-purpose LLM assistant, and $+1.6$
over the production \ims{}-native agent.

\begin{table}[H]
    \centering
    \caption{Comparison against available alternatives (gold-reference quality,
    1--5). System names are generalized.}
    \label{tab:competitor}
    \footnotesize
    \begin{tabular}{@{}l c c l@{}}
        \toprule
        \textbf{System} & \textbf{Quality} & \textbf{$\Delta$} & \textbf{Evidence access} \\
        \midrule
        \rowcolor{inkB!12}
        \textbf{\system{} v2 (ours)} & \textbf{4.6/5} & --- & all 8 sources + HITL \\
        \system{} v1                & 4.2/5 & $-0.4$ & all 8, single-pass \\
        General LLM assistant       & 3.5/5 & $-1.1$ & no bridge access \\
        Production \ims{} agent     & 3.0/5 & $-1.6$ & metadata only \\
        \bottomrule
    \end{tabular}
\end{table}

The ordering is informative. All four systems use comparable underlying models;
what separates them is what they can see and how they are orchestrated. This is
consistent with Section~\ref{sec:res_bridge} and with the broader finding in the
incident-management literature that grounding, not raw model capability, is the
operative variable~\cite{zhang2024incontext,chen2024rcacopilot}.

\subsection{Per-Dimension Analysis}
\label{sec:res_dimensions}

Table~\ref{tab:dimensions} decomposes the all-source configuration \emph{without}
HITL into its strongest and weakest dimensions. The system is strong on
narrative dimensions---chronological coherence and impact/mitigation clarity
both score 4.67/5, and overall quality is 4.38/5---and adequate on action-item
specificity (4.00/5). Every weak dimension is \emph{coverage}-oriented: timeline
trigger events (47.9\%), self-sufficiency (43.6\%), and impact-scope coverage
(39.3\%).

\begin{table}[H]
    \centering
    \caption{Per-dimension analysis of the all-source configuration without
    HITL. Upper group: judge dimension scores (1--5). Lower group: coverage
    rates (\%).}
    \label{tab:dimensions}
    \footnotesize
    \setlength{\tabcolsep}{5pt}
    \begin{tabular}{@{}l c l@{}}
        \toprule
        \textbf{Dimension} & \textbf{Value} & \textbf{Assessment} \\
        \midrule
        Chronological coherence      & 4.67 & Strong \\
        Impact \& mitigation clarity & 4.67 & Strong \\
        Overall quality              & 4.38 & Strong \\
        Action-item specificity      & 4.00 & Adequate \\
        \midrule
        \rowcolor{inkE!8}
        Timeline trigger events      & 47.9\% & Weak (target) \\
        \rowcolor{inkE!8}
        Self-sufficiency             & 43.6\% & Weak (target) \\
        \rowcolor{inkE!8}
        Impact-scope coverage        & 39.3\% & Weak (target) \\
        \bottomrule
    \end{tabular}
\end{table}

This split is not coincidental. The narrative dimensions ask the model to
organize what it has; the coverage dimensions ask it to know things that no
automated source recorded. The weak dimensions are therefore exactly the ones
HITL pool correction targets, which is consistent with the $+9.9$-point recall
gain in Section~\ref{sec:res_hitl}, and they define our primary improvement
targets for the automated path.

\subsection{Human Evaluation (RQ4)}
\label{sec:res_human}

Beyond automated metrics, two on-call engineers evaluated generated postmortems
against real incidents they had personally resolved
(Table~\ref{tab:human}). They rated overall satisfaction \textbf{95/100},
judged that the automated draft ``gets them 90--95\% of the way there'' before
any intervention, and \textbf{100\% reported they would use the system in
production}. They reported authoring time dropping from \emph{hours to minutes}.

\begin{table}[H]
    \centering
    \caption{Human evaluation (two on-call engineers, incidents they personally
    resolved).}
    \label{tab:human}
    \footnotesize
    \begin{tabular}{@{}l c@{}}
        \toprule
        \textbf{Metric} & \textbf{Result} \\
        \midrule
        Overall satisfaction              & \textbf{95 / 100} \\
        Would use in production           & 100\% \\
        Automated completeness (pre-HITL) & 90--95\% \\
        Authoring time vs.\ manual        & hours $\rightarrow$ minutes \\
        \bottomrule
    \end{tabular}
\end{table}

Two qualitative themes emerged and are worth recording because they are not
visible in any automated metric. First, reviewers valued the system's
\emph{conservative} stance on action items---emitting only follow-ups explicitly
grounded in evidence, and declining to propose plausible-sounding generic ones---
and described this as the property that made them willing to trust the rest of
the document. Second, they independently identified the compounding effect of
pool correction (one fix improving several sections at once) as the feature that
distinguished the tool from editing a generated draft by hand.

With respect to RQ4, the human ratings are directionally consistent with the
automated metrics: the configuration the metrics rank highest is the one the
engineers rated 95/100 and described as near-complete. We stress that two
raters cannot establish statistical agreement between human judgment and our
metric suite; this is a consistency check, not a validation, and we return to it
in Section~\ref{sec:threats}.

%=============================================================================
\section{Discussion}
\label{sec:discussion}

\rih{What actually worked}
The cumulative design makes the causal story legible in a way an ablation table
would not. Bridge data is the dominant lever: it delivers both the largest
quality jump (${\sim}40\%$ relative) and the immediate precision jump, and it
validates the compliance investment required to obtain it. Orchestration then
compounds that win at almost no cost---section-wise generation adds $+0.33$
quality with no new data, and HITL pool correction adds the largest recall gain
from a review step that was already part of the workflow. The pool-correction
design is the linchpin: applying feedback to the evidence rather than to the
prose is what converts a single human correction into a durable, compounding
improvement.

\rih{Precision--recall dynamics are diagnostic, not noise}
The transient recall dip when bridge transcript is first added is the clearest
argument for the three-metric framework. Under a source-relative recall metric,
introducing a dense new source necessarily expands the question set, and a
single-pass draft cannot absorb that expansion in one step. Read alone, recall
says the change was harmful; read alongside quality and precision, which both
rise sharply at the same step, it says the pipeline had just acquired more
knowledge than it yet knew how to use. A single blended score would have hidden
this entirely.

\rih{Implications for building similar systems}
Three lessons generalize. First, \emph{spend on access before you spend on
models}: our largest single gain came from obtaining data, not from a better
prompt or a larger model. Second, \emph{make the human's edit modify the state,
not the output}: the same review effort produced a compounding asset only
because of where it was applied. Third, \emph{do not report one number}: the
metrics disagreed at a critical step, and the disagreement was the most
informative observation in the study.

\rih{Toward machine-readable institutional memory}
A postmortem is read by humans but is increasingly consumed by machines---by
guide-recommendation systems~\cite{jiang2020mitigate,an2024nissist}, by
root-cause retrieval~\cite{chen2024rcacopilot}, and by incident-similarity
search~\cite{chen2020linked}. Those systems are bounded by the quality of the
retrospective corpus they index. Improving postmortems is therefore not only an
end in itself; it raises the ceiling for every downstream agent that learns from
operational history.

%=============================================================================
\section{Threats to Validity}
\label{sec:threats}

\rih{Construct validity}
Our primary quality metric is an LLM judge, which is a proxy for human
preference with documented position, verbosity, and self-enhancement
biases~\cite{zheng2023judging,liu2023geval}. We mitigate this with two
independent metrics from different families and with fixed presentation order,
but we do not claim calibration against human judgment at scale. Our recall
metric is source-relative by construction, so recall values are comparable
\emph{within} a configuration ladder but not across corpora with different
source mixes.

\rih{Internal validity}
The cumulative design confounds order with effect: because each row is a
superset of the row above, we measure the marginal contribution of each source
\emph{given the sources already present}, not its standalone value. A different
addition order could redistribute credit among sources, though it could not
plausibly reassign the dominant effect away from bridge data given the size of
the gap. We chose this design deliberately, since it mirrors the real build and
acquisition sequence, but a partial combinatorial sweep would strengthen the
attribution.

\rih{External validity}
All incidents come from a single organization's operational environment and a
single incident-management toolchain, and both the conventions of postmortem
authoring and the richness of bridge culture vary substantially across
organizations. Not every incident has a bridge call at all, so the system must
degrade gracefully to Tier-1 and Tier-3 sources; we implement that fallback but
do not characterize its quality separately here.

\rih{Conclusion validity}
The human evaluation involved two on-call engineers on a modest incident set.
This is sufficient to establish directional consistency with the automated
metrics and to surface qualitative themes, and insufficient to establish
statistical significance for any of the human-reported figures. The three weak
coverage dimensions (47.9\%, 43.6\%, 39.3\%) are reported without confidence
intervals for the same reason.

\rih{Reporting limits}
Consistent with Section~\ref{sec:privacy}, all figures are corpus-level
aggregates. We therefore do not report per-incident results or per-team
breakdowns, and readers should not interpret differences below the reported
precision as meaningful.

\rih{Future work}
The three weak coverage dimensions are the natural next targets, both through
richer pool reconciliation and through lighter-weight HITL prompts that
specifically elicit trigger events and impact scope rather than asking for
open-ended review. Scaling the incident corpus, publishing generated
postmortems back into the system of record, and characterizing the no-bridge
fallback are the other three priorities.

%=============================================================================
\section{Conclusion}
\label{sec:conclusion}

We presented \system{}, an agent-orchestrated pipeline for automated incident
postmortem generation, and characterized it through a cumulative
source-addition study rather than a combinatorial sweep. Starting from an
AI-summary baseline, bridge transcript and chat raise quality from 3.0/5 to
4.2/5---a ${\sim}40\%$ relative gain and the single largest contributor of any
addition---after which workplace signals, section-wise generation, and
human-in-the-loop pool correction lift the system to 4.6/5, ahead of its prior
version, a general-purpose LLM assistant, and a production incident-management
agent. Because HITL corrections are written back into the shared evidence pool
rather than into the generated prose, they compound across sections and yield
the largest single recall gain in the study ($+9.9$ points, to 49.3\%) while
simultaneously restoring precision to 96.6\%. Two on-call engineers rated
satisfaction 95/100 and would deploy the system, cutting authoring time from
hours to minutes.

The broader claim we want to make is about where effort should go. Across every
configuration we measured, the binding constraint was evidence access and
orchestration, not model capability. Unlocking and persisting bridge data under
a defensible handling story---scope-limited retrieval inside the existing
compliance boundary, inference-only model use, and human review before
publication---was
worth more than any modeling change we tried, and it is the part of this work
most readily transferred to another organization. By pairing that access with
lightweight orchestration, \system{} both improves postmortems today and
produces the structured, high-quality incident records that the next generation
of autonomous incident agents will need to learn from.

%=============================================================================
\balance

\end{document}